\documentclass[11pt]{article}
\usepackage[margin=1in]{geometry}
\usepackage{amsmath,amssymb,bm}
\usepackage{graphicx}
\usepackage{setspace}
\usepackage[numbers,sort&compress,super]{natbib}
\usepackage{lineno}
\usepackage[colorlinks=true,linkcolor=blue,citecolor=blue,urlcolor=blue]{hyperref}
\newcommand{\bP}{\bm{P}}
\newcommand{\bu}{\bm{u}}
\newcommand{\bh}{\bm{h}}
\newcommand{\bk}{\bm{k}}
\newcommand{\bsig}{\bm{\sigma}}
\newcommand{\bD}{\mathsf{D}}
\newcommand{\bOm}{\bm{\Omega}}
\newcommand{\DKY}{D_{\mathrm{KY}}}

\title{\textbf{Linearly stabilizing polar stress drives hyperchaos scaling with defects in active fluids}}
\author{Zhenlu Cui\\[4pt]
\small Department of Mathematics and Computer Science, Fayetteville State University,\\
\small Fayetteville, North Carolina 28301, USA. Email: \texttt{zcui@uncfsu.edu}}
\date{}

\begin{document}
\maketitle

\begin{abstract}
\noindent
Active fluids of filaments and motors become chaotic as topological defects
proliferate, but which terms of their hydrodynamics control that chaos is
unclear. Polar active fluids carry two couplings that nematic ones lack:
self-advection and a polar active stress. The polar stress is routinely
neglected. It is higher order in gradients, absent from the instability
threshold, and lowers every oblique growth rate. Here we show that near onset it
nonetheless decides the dynamics. In a two-dimensional contractile polar fluid,
it turns quasiperiodic flow into hyperchaos by withdrawing energy from ordered
regions and depositing it in defect cores; self-advection, the coupling usually
retained, does not. The chaos is extensive. As the domain grows from 3 to 21
defects, the number of positive Lyapunov exponents rises from 2 to 24, about one
per defect beyond the smallest domain. Counting defects, routine in
experiments, therefore estimates how many unstable directions active turbulence
has.
\end{abstract}

\section*{Introduction}

Active liquid crystals convert chemical energy into stress and
flow\cite{Marchetti2013,Prost2015,Doostmohammadi2018}. Their ordered states are
generically unstable\cite{SimhaRamaswamy2002}, and beyond onset they flow
spontaneously\cite{Voituriez2005} and then turn chaotic, a state known as active
turbulence that is seen in bacterial
suspensions\cite{Dombrowski2004,Wensink2012}, in microtubule--motor
films\cite{Sanchez2012} and in actin layers\cite{Schaller2010}. Active
turbulence is organized by topological defects, which are created and
annihilated continually\cite{Giomi2013,Thampi2013,Giomi2015,Alert2022}. Their
number is one of the quantities experiments measure most
routinely\cite{Sanchez2012,Wensink2012,Tan2019}. How it relates to the
complexity of the chaotic dynamics, and which terms of the hydrodynamic theory
control that complexity, are open questions. In an active paranematic fluid whose activity is confined to a spot, the finite-time Lyapunov exponent becomes nonzero only once a third defect has entered the spot\cite{Partovifard2026}. Full Lyapunov spectra have recently been computed for a minimal polar model of bacterial turbulence\cite{Boutros2026}. Yet how the number of unstable directions relates to the number of defects has not been measured.

A \emph{polar} active fluid, whose constituents distinguish head from tail,
differs from a nematic one through terms odd under $\bP\to-\bP$, where $\bP$ is
the polarization. Two arise at leading order in gradients. One is the
self-advection $w_{0}(\bP\cdot\nabla)\bP$ of flocking
models\cite{Vicsek1995,TonerTu1995}. The other is the polar active stress
$\zeta_{1}(\partial_{i}P_{j}+\partial_{j}P_{i})$, which stands beside the
nematic active stress $\zeta P_{i}P_{j}$ and whose coefficient $\zeta_{1}$ we
call the polar activity. The two have had very different fates. Self-advection
is retained almost universally. The polar active stress is derived from
microscopic filament--motor models, where it is set by the rate at which motors
sort filaments by polarity\cite{LiverpoolMarchetti2005,Ahmadi2005}, and it
appears in the generic theory of polar active gels\cite{Kruse2005,Joanny2007}.
Yet it is commonly omitted, on the grounds that it is higher order in the
driving\cite{Marchetti2013}, and active turbulence in polar systems is itself
often modeled with nematic equations\cite{Venkatesh2025}. The constitutive theory is usually built on a
uniform active stress\cite{Kruse2005,Joanny2007,Julicher2018}. So are
treatments of spontaneous flow and pattern
formation\cite{Voituriez2005,GiomiMarchetti2012,Tjhung2011} and of defects in
polar active matter\cite{Ronning2023}, the kinetic theory of polar
suspensions\cite{SaintillanShelley2008}, and lattice-Boltzmann simulations of
polar active gels\cite{Cates2009}. This is distinct from a spatially varying activity
$\zeta(\bm r)$\cite{Ruske2022}: here the activity is uniform, and the stress
itself is built from gradients of $\bP$.

Linear stability analysis appears to justify the omission: the polar active
stress does not enter the instability threshold at all, and where it changes
a growth rate, it lowers it. Here we show that it is nonetheless decisive. Near onset, in a contractile polar fluid, it converts a
quasiperiodic flow into hyperchaos, with two positive Lyapunov exponents, while
self-advection produces at most weak chaos. It does so by acting as an energy
pump: it withdraws energy from ordered regions and deposits it in the defect
cores, which the linear problem about the ordered state cannot see. The
resulting chaos is extensive. In domains holding from 3 to 21 defects, the
number of positive Lyapunov exponents grows from 2 to 24, at about one per
defect beyond the smallest domain, so that the defect density sets the density
of unstable directions. Removing the defects, by opposing self-advection,
removes the hyperchaos.

\section*{Results}

\subsection*{A polar stress that linear theory calls harmless}

We consider a two-dimensional polarization $\bP$ of variable modulus in
inertialess, incompressible flow, with free energy
$F=\int[\tfrac{a}{2}|\bP|^{2}+\tfrac{b}{4}|\bP|^{4}
+\tfrac{K_{1}}{2}(\nabla\cdot\bP)^{2}+\tfrac{K_{3}}{2}(\nabla\times\bP)^{2}]$
and molecular field $\bh=-\delta F/\delta\bP$. The polarization obeys
\begin{equation}
\partial_{t}\bP+(\bu\cdot\nabla)\bP+w_{0}(\bP\cdot\nabla)\bP
=\lambda\bD\cdot\bP+\bOm\cdot\bP+\bh/\gamma,
\label{eq:P}
\end{equation}
where $\bD$ and $\bOm$ are the symmetric and antisymmetric parts of the
velocity gradient. The flow satisfies $\nabla\cdot\bsig=\nabla p$ and
$\nabla\cdot\bu=0$, with
\begin{equation}
\bsig=2\eta\bD-\tfrac{\lambda}{2}(\bP\bh+\bh\bP)+\tfrac12(\bP\bh-\bh\bP)
+\bsig^{E}+\zeta\bP\bP+\zeta_{1}(\nabla\bP+\nabla\bP^{\top}),
\label{eq:sigma}
\end{equation}
where $\bsig^{E}$ is the Ericksen stress. Every passive coupling in
Eq.~\eqref{eq:P} carries its Onsager-reciprocal stress in Eq.~\eqref{eq:sigma},
so the passive sector is strictly relaxational and any chaos is attributable to
the three active terms $\zeta$, $\zeta_{1}$ and $w_{0}$ (Methods). We use units
with $\eta=\gamma=b=1$ and $a=-1$, and a periodic square of side $L$ measured
in the coherence length $\ell=\sqrt{K_{3}/|a|}$; unless stated otherwise
$L/\ell=2\pi$, $\lambda=0.2$, $K_{1}=0.4$ and $K_{3}=1$. The equations are
solved by fully resolved pseudospectral simulation, and Lyapunov spectra are
computed by QR on the tangent flow (Methods).

The uniformly ordered state $\bP=\hat{\bm x}$ loses stability at a contractile
activity that we obtain in closed form,
\begin{equation}
\zeta_{c}=K_{1}k_{\min}^{2}\Big[\frac{1-\lambda}{2}
+\frac{2\eta}{\gamma(1-\lambda)}\Big],
\label{eq:zc}
\end{equation}
with $k_{\min}=2\pi/L$. The critical mode is a splay mode with wavevector
perpendicular to the polarization, at which every coupling between the two
components of the perturbation vanishes, the $\zeta_{1}$ coupling included.
The threshold is therefore independent of $\zeta_{1}$, and also of $w_{0}$,
which adds the same imaginary shift to both eigenvalues at every wavevector and
so changes no growth rate. These axial modes saturate into essentially
one-dimensional states; two-dimensional structure first becomes unstable at the
oblique modes $\bk=(\pm1,\pm2)$, at $\zeta=9.66$. Away from the axes, the polar
stress does change growth rates, and it lowers them
(Fig.~\ref{fig:linear}a). At $\zeta=12$, switching on $\zeta_{1}=5$ lowers the
largest growth rate of all $36$ oblique modes with $|k_{x}|,|k_{y}|\le3$,
leaves the $12$ axial ones unchanged and raises none. The first oblique onset
moves up from $\zeta=9.66$ to $10.85$. A closed-form dispersion relation
(Supplementary Note~1) shows why: the polar stress drives a flow only through
the component of the perturbation perpendicular to $\bk$, every growth rate is
exactly even in $\zeta_{1}$, and the change does not grow as $k^{2}$, so the
term is not a renormalization of the elastic constants. By the usual test,
then, neither polar term matters, and the polar stress, if anything, calms the
fluid.

\subsection*{The polar stress drives hyperchaos; self-advection does not}

\begin{figure}[h]
\centering
\includegraphics[width=\textwidth]{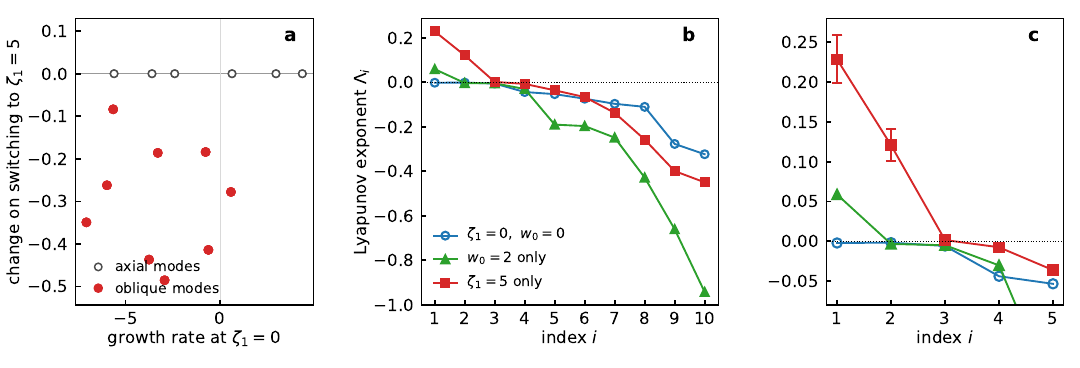}
\caption{\textbf{Linear theory calls the polar stress harmless, but it drives
hyperchaos.} \textbf{a}, Change in the largest growth rate of each lattice mode
with $|k_{x}|,|k_{y}|\le3$ when the polar activity is switched from
$\zeta_{1}=0$ to $5$, at $\zeta=12$, against its value at $\zeta_{1}=0$.
Axial modes (open circles), including the critical one, are unchanged; every
oblique mode (filled circles) is lowered. Symmetry-related modes coincide.
\textbf{b}, Lyapunov spectra at $\zeta=12$, $\lambda=0.2$, over records of
$T=200$. Circles: head--tail symmetric limit, a relative periodic orbit with
three vanishing exponents. Triangles: self-advection alone, $w_{0}=2$, with one
small positive exponent. Squares: polar active stress alone, $\zeta_{1}=5$,
with two positive exponents. \textbf{c}, The five leading exponents, magnified;
error bars are standard errors of windowed rates for this record. Combining it
with three further independent records gives $\Lambda_{1}=0.19\pm0.01$ and
$\Lambda_{2}=0.10\pm0.01$ (Methods).}
\label{fig:linear}
\end{figure}

Figure~\ref{fig:linear}b,c compares Lyapunov spectra at $\zeta=12$. This
activity lies a quarter above the oblique onset of the head--tail symmetric
fluid, but only a ninth above the onset of the fluid with $\zeta_{1}=5$, which
is therefore the less strongly driven of the two. In the head--tail symmetric
limit, the three leading exponents vanish, $\Lambda_{1}=-0.002$,
$\Lambda_{2}=-0.002$ and $\Lambda_{3}=-0.006$ over a record of $T=200$, while
$\Lambda_{4}=-0.044$. The pattern is periodic in shape, a single frequency
and its harmonics, while it drifts steadily: the state is a relative
periodic orbit, quasiperiodic in the laboratory frame, whose three neutral
directions (along the flow and along the two translations of the box) account
for the three zero exponents (Supplementary Note~2). In this limit, chaos sets in
only between $\zeta=12$ and $13$, by the breakdown of a torus.

The polar active stress alone, $\zeta_{1}=5$, gives two positive exponents.
Four independent records, at three spectral truncations and of total length
$T\simeq1040$, agree within their errors (Methods); their weighted means are
$\Lambda_{1}=0.19\pm0.01$ and $\Lambda_{2}=0.10\pm0.01$, so the second exponent
lies about ten standard errors above zero. Each record also resolves it on its
own, at between three and seven standard errors. Uncertainties are standard
errors of rates over windows of length $25$ (Methods). The Kaplan--Yorke
dimension of the record in Fig.~\ref{fig:linear} is
$\DKY\simeq7.4$\cite{KaplanYorke1979}. This is hyperchaos, in the sense that
more than one tangent direction expands, and integration to $T=1325$ shows no
approach to an ordered state.
The onset in $\zeta_{1}$ is sharp: at $\zeta_{1}=0.9$ the attractor is still
quasiperiodic, and from $\zeta_{1}=1.4$ to $5$, it is hyperchaotic. In units of
$|a|$ and $\ell$, the threshold is of order unity,
$0.9<\zeta_{1}/|a|\ell<1.4$.

Self-advection behaves differently. With $\zeta_{1}=0$, at $w_{0}=2$, there is a
single positive exponent, $\Lambda_{1}\simeq0.06$ (Fig.~\ref{fig:linear}b,c);
at $w_{0}=1$, $\Lambda_{1}=0.11\pm0.03$ but $\Lambda_{2}=0.025\pm0.020$, not
resolved from zero over $T=275$, and resolving it at three standard errors
would take a record about six times longer; by $w_{0}=3$ there is no chaos. The
coupling that is almost always kept produces at most marginal hyperchaos, in a
narrow window, whereas the coupling that is almost always dropped produces it
robustly.

The effect belongs to the regime near onset. At $\zeta=25$, about $2.6$ times
the oblique onset, the head--tail symmetric fluid is hyperchaotic by itself,
with three positive exponents, and the polar stress is no longer decisive. It
is also specific to contractile activity: on the extensile branch, at the same
distance above onset, the polar stress leaves the state stationary, while
self-advection alone produces chaos with a single positive exponent
(Supplementary Note~3).

\subsection*{An energy pump into defect cores}

\begin{figure}[h]
\centering
\includegraphics[width=\textwidth]{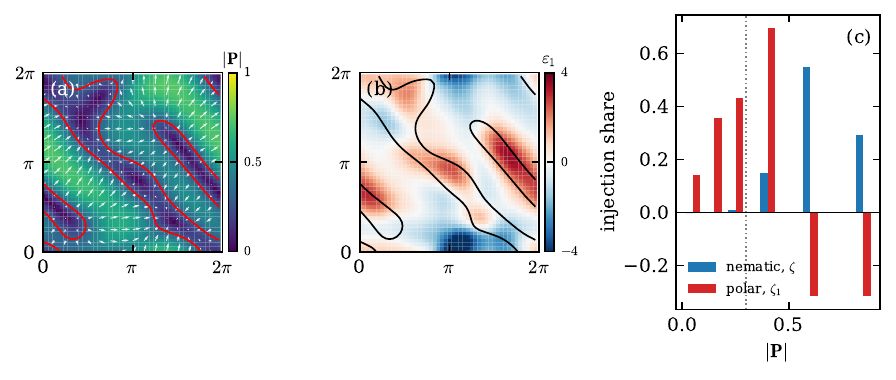}
\caption{\textbf{The polar active stress pumps energy into defect cores.} At
$\zeta=12$, $\zeta_{1}=5$, $w_{0}=0$. \textbf{a}, Polarization modulus $|\bP|$
with director; red contours mark $|\bP|=0.3$ and enclose the defect cores.
\textbf{b}, Local injection by the polar active stress on the same snapshot,
positive (red) at and around the cores and negative (blue) in ordered regions;
black contours repeat the cores of \textbf{a}. \textbf{c}, Share of each
stress's net injection by local order, accumulated over $380$ snapshots. The
nematic active stress (blue) injects in the ordered bulk; the polar active
stress (red) injects into the cores and withdraws from ordered regions. The
dotted line marks $|\bP|=0.3$.}
\label{fig:pump}
\end{figure}

Where does the polar stress do its work? The free energy obeys
\begin{equation}
\frac{\mathrm{d}F}{\mathrm{d}t}=-2\eta\!\int\!|\bD|^{2}-\frac{1}{\gamma}\!\int\!|\bh|^{2}
-\!\int\!(\varepsilon_{0}+\varepsilon_{1})+w_{0}\!\int\!\bh\cdot(\bP\cdot\nabla)\bP,
\label{eq:budget}
\end{equation}
with local injection densities $\varepsilon_{0}=\zeta P_{i}P_{j}\mathsf{D}_{ij}$
and $\varepsilon_{1}=\zeta_{1}(\partial_{i}P_{j}+\partial_{j}P_{i})\mathsf{D}_{ij}$
(with the sign convention that $-\varepsilon$ is injected). We evaluate both on
$380$ snapshots of the hyperchaotic attractor and condition them on the local
order $|\bP|$ (Fig.~\ref{fig:pump}). The two stresses work in complementary
places. The nematic stress injects all but about a hundredth of its net energy
where $|\bP|>0.3$, driving the ordered bulk. The polar stress deposits
$0.93\pm0.06$ of its net injection in the defect cores, $|\bP|<0.3$, and a
further $0.69$ in their immediate surroundings. It withdraws energy from
well-ordered regions: the shares for $0.5\le|\bP|<0.7$ and $|\bP|\ge0.7$ are
$-0.31$ and $-0.32$. At a core, $\nabla\bP$ is large and has the radial or
hyperbolic structure of the defect. The flow driven by the force
$\zeta_{1}\nabla^{2}\bP$ is organized by that structure, and the strain it
produces is aligned with the stress, so the work is positive. In ordered
regions, the gradient is weak and misaligned with the strain.

The polar stress does not create the cores. With $\zeta_{1}=0$ and $5$, regions
with $|\bP|<0.3$ cover about a fifth of the area and hold about three defects
per snapshot, all of charge $\pm1$, in both cases. The quasiperiodic and
hyperchaotic states are alike in structure and differ in the energy delivered
to that structure. This resolves the apparent paradox of the linear analysis.
Linear theory is posed about the ordered state, and there the polar stress
removes energy, as it does from the well-ordered regions of the attractor. The
energy it supplies enters where order is lost, at the defects, which the linear
problem about the ordered state cannot see.

\subsection*{Defects set the number of unstable directions}

\begin{figure}[h]
\centering
\includegraphics[width=\textwidth]{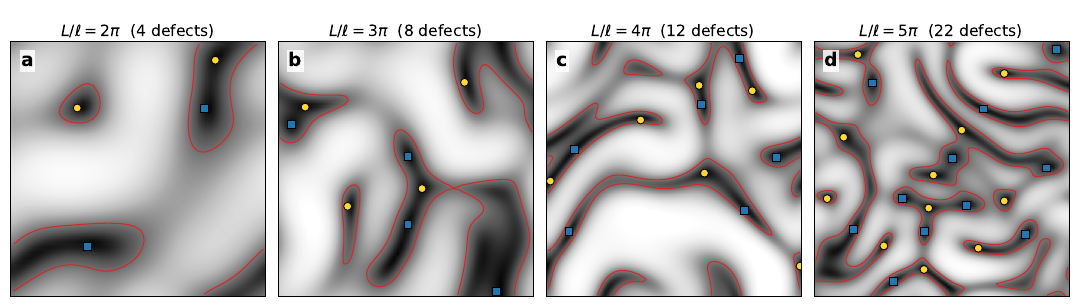}
\caption{\textbf{The defect density is an intrinsic property of the chaotic
state.} Snapshots of $|\bP|$ (white ordered, black disordered) at
$L/\ell=2\pi$, $3\pi$, $4\pi$ and $5\pi$ (\textbf{a}--\textbf{d}), at otherwise
identical dimensionless parameters ($\zeta/|a|=12$, $\lambda=0.2$,
$K_{1}/K_{3}=0.4$, $\zeta_{1}/|a|\ell=5$, $w_{0}=0$). Red contours mark
$|\bP|=0.3$; yellow circles and blue squares mark defects of charge $+1$ and
$-1$. Time-averaged defect numbers are $3.0$, $7.6$, $14.1$ and $21.1$.
Movies of the four states are in Supplementary Movies~1--4.}
\label{fig:snap}
\end{figure}

If the defects are where the polar stress acts, their number should control the
complexity of the chaos. We tested this by repeating the calculation in domains
of side $L/\ell=3\pi$, $4\pi$ and $5\pi$, at otherwise identical dimensionless
parameters and the same resolution per coherence length (Methods). The defect
population grows with the domain while its density stays fixed
(Fig.~\ref{fig:snap}). Over records of $T\simeq500$, the mean number of defects
is $3.0\pm0.2$, $7.6\pm0.3$, $14.1\pm0.4$ and $21.1\pm0.6$ at $L/\ell=2\pi$,
$3\pi$, $4\pi$ and $5\pi$, a density of $0.077$, $0.086$, $0.089$ and $0.085$
per $\ell^{2}$, or one defect per $11$ to $13\,\ell^{2}$, while the core area
fraction stays near $0.2$. The defect spacing, about $3.4\,\ell$, is therefore an
intrinsic length of the nonlinear state, although the linear problem selects
none: the most unstable mode is always the largest the domain admits. In the
domain used above, it is comparable to the domain itself.

\begin{figure}[h]
\centering
\includegraphics[width=\textwidth]{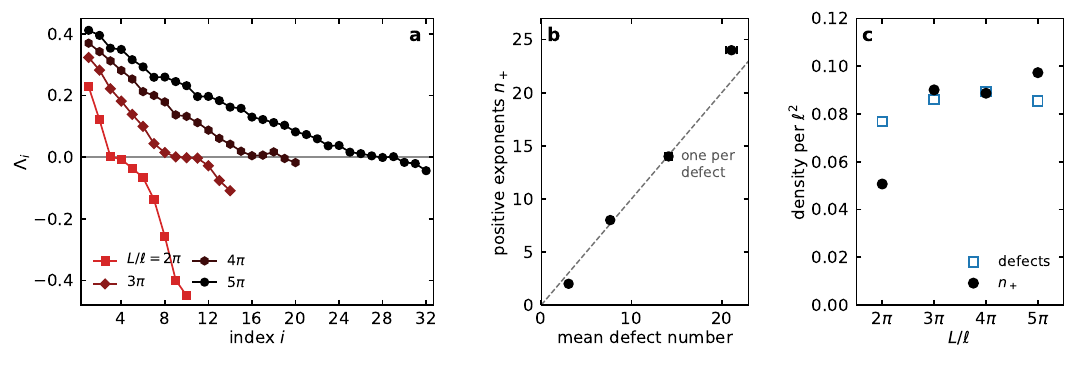}
\caption{\textbf{One unstable direction per defect.} \textbf{a}, Lyapunov
spectra at the four domain sizes of Fig.~\ref{fig:snap}, with $10$, $14$, $20$
and $32$ exponents computed over records of $T=200$, $1500$, $250$ and $250$;
there are $2$, $8$, $14$ and $24$ positive exponents. \textbf{b}, Number of
positive exponents $n_{+}$ against the mean number of defects, with standard
errors from blocks of length $50$; the dashed line marks one positive exponent
per defect. \textbf{c}, Densities per $\ell^{2}$ of defects (open squares) and
of positive exponents (filled circles). Beyond the smallest domain, both are
nearly constant and nearly equal.}
\label{fig:extensive}
\end{figure}

The Lyapunov spectra follow the defects (Fig.~\ref{fig:extensive}a). There are
$n_{+}=2$, $8$, $14$ and $24$ positive exponents at the four sizes, computed
from $10$, $14$, $20$ and $32$ exponents over records of $T=200$, $1500$, $250$
and $250$. In each of the larger domains, the last positive exponent lies more
than three standard errors above zero, $\Lambda_{8}=0.015\pm0.004$,
$\Lambda_{14}=0.042\pm0.010$ and $\Lambda_{24}=0.038\pm0.008$, and is followed
by a cluster of near-zero exponents containing the three symmetry zeros, and
then by a negative tail. The number of positive exponents is proportional to the
number of defects (Fig.~\ref{fig:extensive}b): per defect it is $0.66\pm0.04$
at $2\pi$ and $1.05\pm0.04$, $0.99\pm0.03$ and $1.14\pm0.03$ at the three larger
sizes. Equivalently, the density of positive exponents is $0.090$, $0.089$ and
$0.097$ per $\ell^{2}$ beyond the smallest domain, tracking the defect density,
while both counts triple (Fig.~\ref{fig:extensive}c). At $4\pi$ and $5\pi$, one
or two further exponents in the near-zero cluster are not resolved from zero,
which could raise those ratios by about $0.1$ (Supplementary Note~5); the constant is close to one,
but we do not claim it is exactly one. The smallest domain, which holds about
three defects in a box barely larger than their spacing, is finite-size
suppressed.

This is the extensive chaos expected of spatiotemporal
systems\cite{Ruelle1982,CrossHohenberg1993,Egolf2000,Woo2026}: the large system
is not one strongly coupled chaotic object, and the number of its unstable
directions grows in proportion to its area. What our results add is the scale
that sets the proportion. In this active fluid, the density of unstable
directions is set by the density of defects, at about one per defect.

\subsection*{The unstable directions are spread out, not attached to defects}

It would be natural to read ``one unstable direction per defect'' as one
unstable mode living on each core. We tested that reading, and it fails. We
measure the localization of a tangent direction as the fraction of its squared
amplitude that falls in $|\bP|<0.3$, divided by the area fraction of that
region, so that unity means no preference. At $L/\ell=2\pi$, the four leading
covariant Lyapunov vectors\cite{Ginelli2007}, spanning the two positive
exponents and the leading neutral directions, give $1.30$, $1.25$, $1.35$ and
$1.30$: tangent amplitude prefers weakly ordered regions slightly, but the
second unstable direction does so no more than the first or the neutral ones.
At $4\pi$ and $5\pi$, the unstable subspace (the span of the first $n_{+}$
Gram--Schmidt vectors, which does not depend on the basis) gives $1.36$ and
$1.42$, against $1.35$ and $1.32$ for the remaining computed directions, and
widening the region to within $\ell$ of a core reduces the excess to $1.05$.

Localized injection and delocalized instability are reconciled by the flow,
which is not local. When the Stokes problem is solved with the polar stress
alone, the driven flow carries $0.21$ of its kinetic energy in the cores, which occupy
$0.23$ of the area, and its spectral centroid lies at the box scale. The
response to a concentrated force decays as $1/\eta k^{2}$, so energy injected at
the cores appears as flow spread over the domain. The relation between defects
and unstable directions is therefore one between two densities, not a
one-to-one assignment of modes to cores.

\subsection*{Removing the defects removes the hyperchaos}

\begin{figure}[h]
\centering
\includegraphics[width=\textwidth]{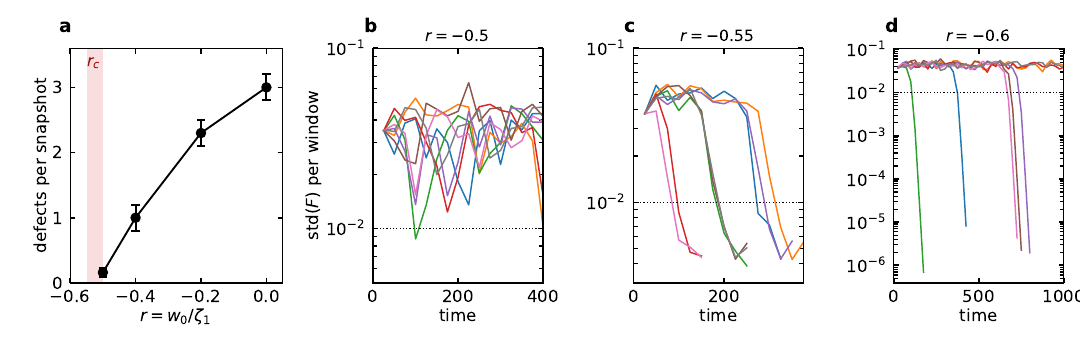}
\caption{\textbf{Removing the defects removes the hyperchaos.} Along the ray
$\zeta_{1}=5$, $w_{0}=5r$, on which self-advection opposes the polar stress.
\textbf{a}, Mean number of defects per snapshot against $r=w_{0}/\zeta_{1}$; the
shaded band marks the interval in which the hyperchaotic attractor is lost.
\textbf{b}--\textbf{d}, Standard deviation of the free energy in successive
windows of length $25$ for eight trajectories at each of three values of $r$,
quenched from the $r=-0.4$ attractor. At $r=-0.5$ all remain chaotic to $T=400$;
at $-0.55$ all collapse onto a periodic orbit; at $-0.6$ five of eight collapse
onto a traveling wave by $T=1000$. The dotted line marks the collapse
criterion. Panels are scaled to their own data.}
\label{fig:boundary}
\end{figure}

A test of the mechanism is to remove the defects while keeping the polar
stress. Opposing self-advection does this. Under $\bP\to-\bP$ the dynamics at
$(\zeta,\zeta_{1},w_{0})$ maps exactly onto that at $(\zeta,-\zeta_{1},-w_{0})$,
so only $|\zeta_{1}|$, $|w_{0}|$ and the relative sign of the two couplings are
physical. Where they oppose, the dynamics is organized by their ratio
$r=w_{0}/\zeta_{1}$: states at $r=-0.4$ with $(\zeta_{1},w_{0})=(5,-2)$ and
$(2,-0.8)$ agree on both exponents across a $2.5$-fold change in coupling
strength. Along the ray $\zeta_{1}=5$, $w_{0}=5r$, the defect population
collapses as $|r|$ grows (Fig.~\ref{fig:boundary}a): from $3.0\pm0.2$ per
snapshot at $r=0$ to $2.3\pm0.2$, $1.0\pm0.2$ and $0.16\pm0.07$ at $r=-0.2$,
$-0.4$ and $-0.5$, while the core area fraction falls from $0.21$ to $0.03$.
Opposing self-advection does not weaken the polar injection, which grows across
the same range; it removes the cores to which that injection would be
delivered.

The hyperchaos follows the defects. In ensembles of eight trajectories
(Fig.~\ref{fig:boundary}b--d), none collapses to an ordered state by $T=400$ at
$r=-0.5$; there the mean lifetime exceeds $1000$ at $95\%$ confidence. At
$r=-0.55$, by contrast, all eight collapse, with mean lifetime $188\pm66$. The hyperchaotic
attractor is therefore lost at $r_{c}\in(-0.55,-0.5)$, where the defects have
almost disappeared. Beyond $r_{c}$, chaos survives only as a transient, which
drains into a periodic orbit near the boundary and into a traveling wave further
out. The transition is not hysteretic: ramping $r$ back from the ordered state
returns the system to chaos at once (Supplementary Note~4).

\section*{Discussion}

The case for dropping the polar active stress has rested on its being higher
order in the driving and on its absence from the linear instability
threshold\cite{Marchetti2013}. The second is exact. But absence from the
threshold is not absence from the dynamics: near onset, in contractile systems,
retaining the term changes the attractor from quasiperiodic to hyperchaotic.
Linear stability analysis misleads here in a definite direction, and the reason
is identifiable. The linear problem is posed about the ordered state, where the
polar stress removes energy, while the flowing state is organized by defects,
where it supplies energy. Where the question is the onset of spontaneous flow,
the term may be dropped, as Eq.~\eqref{eq:zc} guarantees; where the question is
the character of the flowing state, it cannot be.

The defects then set how chaotic that state is. The density of unstable
directions matches the density of defects, about one per defect, over a range
in which both counts triple. The defect spacing is an intrinsic length that
the linear problem does not select. Once the domain holds several defect
spacings, the density of unstable directions converges, as has been found in
other spatiotemporal systems where the approach to extensivity has been
mapped\cite{Fishman2006,Tajima2002}. Far above onset, active nematic
turbulence is high dimensional even in a defect-free
description\cite{Hillebrand2025}; near onset, where defects organize the flow,
we find that they set the number of unstable directions. Extensive chaos has recently been reported in a
nonreciprocal flocking model\cite{Woo2026}, and the attractor dimension of
bacterial turbulence has been bounded and computed in the Toner--Tu--Swift--Hohenberg
model\cite{Boutros2026}; here the extensive unit is identified with a structure
that experiments can see.

This has an experimental use. Lyapunov spectra are not accessible in
experiments, where a stretching rate and a topological entropy have been
obtained from defect motion\cite{Tan2019}, but defect counts are routinely
measured\cite{Sanchez2012,Wensink2012}. If the correspondence holds in
defect-mediated active turbulence more generally, counting defects estimates the
number of unstable directions. The contractile--extensile asymmetry gives a
second handle: because the polar stress drives the chaos on the contractile side and
self-advection on the extensile side, the same measurement in actomyosin
layers\cite{Schaller2010} and in microtubule--motor films\cite{Sanchez2012}
should not agree. Is the polar stress large enough to matter? Since $\zeta_{1}$
carries one more length than $\zeta$, $\zeta_{1}\sim\zeta\ell_{p}$, with
$\ell_{p}$ a microscopic polar length such as the filament length or the motor
run length. The threshold $\zeta_{1}/|a|\ell\simeq1$ then reads
$\ell_{p}/\ell\gtrsim|a|/\zeta$: at the activity of Fig.~\ref{fig:linear}, the
polar length need only exceed about a twelfth of the coherence length. In dense
actomyosin, with coherence and filament lengths both near a micron, this is not
demanding.

The study has limits. The constant of about one unstable direction per defect
is measured at one activity, one flow-alignment parameter and one value of the
polar activity, and we have not shown that it is universal; at the largest size
it is $1.14$, and we cannot exclude a slow drift. The domains are periodic, the
dynamics deterministic and the localization measurements rest on one snapshot
per size. We count positive exponents, which bound the attractor dimension from
below, rather than computing that dimension at the larger sizes, which would
require several times as many exponents.

\section*{Methods}

\subsection*{Model and energy budget}
Equations~\eqref{eq:P} and \eqref{eq:sigma} follow the standard polar active
gel theory\cite{Kruse2005,Joanny2007,Marchetti2013}. The Ericksen stress is
$\sigma^{E}_{ij}=-K_{1}(\nabla\cdot\bP)\partial_{i}P_{j}
-K_{3}(\nabla\times\bP)\epsilon_{jk}\partial_{i}P_{k}$, with the derivative
index as the divergence index; with the indices transposed, advection becomes a
spurious energy source. The passive stresses $\bsig^{E}$,
$\tfrac12(\bP\bh-\bh\bP)$ and $-\tfrac{\lambda}{2}(\bP\bh+\bh\bP)$ are the
Onsager-reciprocal partners of advection, rotation and flow alignment in
Eq.~\eqref{eq:P}; the coefficients $\tfrac12$ and $-\tfrac{\lambda}{2}$ are fixed
by requiring $\int\bsig:\nabla\bu=-\int\bh\cdot(\text{corresponding term})$.
An isotropic active stress $\zeta_{2}(\nabla\cdot\bP)\bm I$ is absorbed into
the pressure, and the polar stress acts only through the force
$\zeta_{1}\nabla^{2}\bP$, the rest of its divergence being a gradient. The
budget Eq.~\eqref{eq:budget} then follows, and holds along trajectories to
$10^{-13}$; we use it as a runtime check. The coherence length is defined by the
bend constant, $\ell=\sqrt{K_{3}/|a|}=1$; the splay length is $0.63\,\ell$.

\subsection*{Numerical method}
Fields are represented by Fourier modes with $|k_{x}|,|k_{y}|\le\kappa$, and the
right-hand side is evaluated pseudospectrally on an $N\times N$ grid and
projected onto the retained set. Because the nonlinearity is quintic, $N\ge6\kappa$
removes aliasing. We use $(\kappa,N)=(7,48)$ at $L/\ell=2\pi$, $(11,72)$ at
$3\pi$, $(14,96)$ at $4\pi$ and $(18,108)$ at $5\pi$, about seven retained modes
per inverse coherence length throughout, with fourth-order Runge--Kutta time
stepping at $\mathrm{d}t=0.01$, $0.006$, $0.005$ and $0.005$. The energy in the
outermost retained shell is below $10^{-7}$ in every run. The Stokes problem is
solved exactly in Fourier space. The implementation was validated against the
variational form of the elastic operator, the reciprocity identity
$\bsig^{E}:\nabla\bu=\bh\cdot(\bu\cdot\nabla)\bP$ (to $7\times10^{-16}$), the
closed-form threshold Eq.~\eqref{eq:zc} (to $10^{-11}$ over ten parameter
sets), and a finite-difference linearization of the solver (to
$4\times10^{-10}$).

Different values of $L/\ell$ are realized at fixed box size $2\pi$ by scaling
$K_{1},K_{3}\to K_{1}/s^{2},K_{3}/s^{2}$ and $\zeta_{1}\to\zeta_{1}/s$, which
reduces $\ell$ by the factor $s$ and leaves every other dimensionless group
unchanged; $s=1$, $1.5$, $2$ and $2.5$. This is equivalent to enlarging the box by
the factor $s$ at fixed parameters, so $L/\ell=2\pi s$ (here $w_{0}=0$;
otherwise $w_{0}\to w_{0}/s$ as well).

\subsection*{Lyapunov spectra and uncertainties}
Exponents are computed by the standard QR method\cite{benettin80,shimada79} on
the tangent flow, orthonormalized in coordinates spanning the retained
subspace; QR in the ambient grid space lets trailing directions drift into the
discarded complement and produces spurious exponents. Exponents are classified
by the accumulated separation $S_{i}(T)=\Lambda_{i}T$, which grows linearly for
a positive exponent and saturates for a vanishing one. Uncertainties are
standard errors of windowed rates: the record is divided into $n$ windows of
length $25$, longer than the correlation time of the local stretching rates,
and $\mathrm{SE}=s_{w}/\sqrt{n}$ with $s_{w}$ the standard deviation of the
windowed rates. Since $\mathrm{SE}\propto T^{-1/2}$, an exponent is resolved
from zero at three standard errors only once
$T\gtrsim T_{0}(3\,\mathrm{SE}_{0}/\Lambda)^{2}$, given the standard error
$\mathrm{SE}_{0}$ at record length $T_{0}$. This rule decides which second
exponents we report as positive. At $L/\ell=2\pi$ and $\zeta_{1}=5$, four
independent records were obtained: the ten-exponent record of
Fig.~\ref{fig:linear}, of $T=200$ at $(\kappa,N)=(7,48)$, which gives
$\Lambda_{1}=0.23\pm0.03$ and $\Lambda_{2}=0.12\pm0.02$; and records of
$T\simeq265$ to $290$ at $(\kappa,N)=(6,48)$, $(7,48)$ and $(10,64)$, with
retained dimensions $338$, $450$ and $882$, which give
$\Lambda_{1}=0.19\pm0.03$, $0.17\pm0.02$ and $0.20\pm0.02$ and
$\Lambda_{2}=0.111\pm0.016$, $0.094\pm0.016$ and $0.082\pm0.024$. The four are
mutually consistent, with $\chi^{2}=2.5$ and $2.1$ for $\Lambda_{1}$ and
$\Lambda_{2}$ on three degrees of freedom, so truncation does not affect the
result; the values quoted in the main text are inverse-variance weighted
means. The Kaplan--Yorke dimension is computed from the cumulative sum of
ten exponents. All reported states were integrated well beyond the transient
lifetimes found near the boundary: to $T=1325$ at $L/\ell=2\pi$, and to $1500$,
$750$ and $750$ at $3\pi$, $4\pi$ and $5\pi$.

\subsection*{Defects and localization}
Defects are located as plaquettes of the collocation grid around which the
angle of $\bP$ winds by $\pm2\pi$; adjacent plaquettes of the same sign are
merged. Counts are taken every $0.5$ to $0.6$ time units over records of
$T\simeq500$, starting from states already on the attractor, with standard errors
from blocks of length $50$. Cores are regions with $|\bP|<0.3$. Covariant Lyapunov vectors at
$L/\ell=2\pi$ are computed by the algorithm of Ginelli \emph{et
al.}\cite{Ginelli2007}: the Gram--Schmidt basis $Q$ is recorded at an analysis
time after a warm-up of $T=22$, the triangular matrices $R$ are stored over a
further $T=38$, and the coefficient matrix $C$ is obtained by iterating
$C\to R^{-1}C$ backwards with column normalization, the covariant vectors being
$QC$. Both windows span four to eight Lyapunov times.

\subsection*{Lifetimes near the boundary}
Ensembles of eight trajectories are quenched from the $r=-0.4$ attractor.
Collapse is declared when the standard deviation of the free energy in windows
of length $25$ stays below $10^{-2}$ for three consecutive windows. Mean
lifetimes are censored exponential maximum-likelihood estimates; where no member
collapses, we give the $95\%$ lower bound.

\section*{Data availability}
The data that support the findings of this study, including Lyapunov logs,
defect records and the states shown in the figures, are available in the
Zenodo repository at \url{https://doi.org/10.5281/zenodo.24373261}\cite{zenodo2026}.

\section*{Code availability}
The simulation and analysis code, with scripts that reproduce every figure,
is available in the same Zenodo repository at
\url{https://doi.org/10.5281/zenodo.24373261}\cite{zenodo2026}.


\section*{Acknowledgements}
The author thanks the Department of Mathematics and Computer Science at
Fayetteville State University for support.

\section*{Author contributions}
Z.C. conceived the study, performed the analysis and simulations, and wrote the
paper.

\section*{Competing interests}
The author declares no competing interests.

\clearpage
\section*{Figures}

\end{document}